\documentclass[11pt,a4paper]{article}

\usepackage[
  backend=biber,
  style=phys,        
  articletitle=true,
  biblabel=brackets  
]{biblatex}
\usepackage{amsfonts}
\usepackage{multirow}
\usepackage{color}
\usepackage{graphicx}
\usepackage{float}
\usepackage{amsmath}
\usepackage{amssymb}
\usepackage{authblk}

\usepackage{subcaption}
\usepackage{comment}
\usepackage{adjustbox}

\usepackage[dvipsnames]{xcolor}
\definecolor{lightblue}{RGB}{80,160,220}

\usepackage[colorlinks=true, linkcolor=Cerulean, citecolor=blue, urlcolor=blue]{hyperref}

\title{\textbf{Quantum oscillon lifespan from particle pair production}}
\author[1]{S. Navarro-Obregón}
\author[2]{S. Bolognesi}

\affil[1]{Departamento de Física Teorica, Atómica y Óptica and Laboratory for Disruptive Interdisciplinary Science (LaDIS), Universidad de Valladolid, 47011 Valladolid, Spain}
\affil[2]{Department of Physics, “Enrico Fermi”, University of Pisa; INFN, Sezione di Pisa, \newline
Largo Pontecorvo, 3, 56127, Pisa, Italy}

\date{}

\begin{document}

\maketitle

\begin{abstract}

We investigate the quantum lifetime of oscillons by studying particle pair production from a classical background. To this end, we employ the worldline instanton formalism, a well-established technique commonly used to describe pair production, especially in the Schwinger effect, where charged particle–antiparticle pairs are produced by a time-dependent electric field. In the case of an oscillon, the problem can instead be formulated, as a first approximation, in terms of particle pair production due to a time-dependent effective mass. This type of particle production has also been investigated in other physical settings, particularly in cosmology. Finally, we propose an approximate definition for the quantum lifetime of an oscillon, which allows us to estimate its decay timescale and compare it with the fundamental frequency and classical lifetime for a small-amplitude oscillon.

\end{abstract}

\section{Introduction}

Oscillons are long-lived, spatially localized, time-dependent solutions of the classical equations of motion in nonlinear field theories  \cite{Dashen:1975,Kudryavtsev:1975,Bogolyubsky:1976,Gleiser:1994,Copeland:1995,Zhang:2020}. These configurations are more general than topological and nontopological solitons, and arise in a broad range of physical contexts, including inflationary cosmology, dark matter models, QCD, and atomic Bose–Einstein condensates \cite{Amin:2012,Flauger:2010,Aurrekoetxea:2023,Kolb:1994,Hormuzdiar:1999,Olle:2020,Kawasaki:2020,Charukhchyan:2014}. 

The term oscillon is reserved to configurations whose classical lifetime is considerably longer than their fundamental oscillation period, which is typically of the order of the inverse of the particle mass scale. Their long lifetimes are closely related to the nonlinearities of the potential, which can lower the oscillon's fundamental frequency below the mass threshold \cite{Gleiser:2008,Gleiser:2009,Fodor:2008}. Unlike Q-balls, whose stability is ensured by a conserved charge, oscillons are not protected by such a conservation law and can therefore decay classically through the emission of perturbative radiation. Nevertheless, a connection between these two types of localized configurations has recently been established \cite{Blaschke:2025,Blaschke2:2025,Blaschke3:2025}. Since the oscillon mass is typically much larger than the mass of the fundamental field quanta, it can be interpreted as a coherent excitation of a large number of particles. As a consequence, it can generally be described as a classical object. The properties of oscillons and their classical lifetimes have been extensively studied in the literature, using both numerical and analytical techniques \cite{Honda:2002,Gleiser:2008,Gleiser:2009,Fodor:2009,Fodor2D:2009,Salmi:2012,Cyncynates:2021,Dorey:2020,Gleiser:2019}. These studies have shown that oscillons can exhibit remarkably long lifetimes, surviving for millions of oscillations, depending on the model and initial conditions. However, a classical description does not necessarily capture the effect of all the mechanisms responsible for their decay.

Some early works suggested that oscillons could have very short quantum lifetimes \cite{Hertzber:2010,Saffin:2014,Olle:2019}.  In particular, the strategy followed in \cite{Hertzber:2010} to analyze the quantum decay of the oscillon consists in assuming that the perturbation around the classical oscillon is a quantum field satisfying canonical commutation relations. Specifically, the author considered initial conditions where the quantum field is initially in its unperturbed vacuum state. The corresponding mode functions are then obtained by solving the linearized equations of motion perturbatively in the small-amplitude parameter and the interaction couplings. Substituting these solutions into the energy density of the quantum fluctuations allows the energy carried away by the produced particles to be computed. In the large-time limit, the quantum decay rate is extracted by comparing the radiated power with the total oscillon energy. The resulting decay rate follows a power-law dependence on the model parameters and the oscillon amplitude. Finally, the author argues that quantum effects may significantly reduce the oscillon lifetime compared to the classical prediction.

However, as claimed in \cite{Evslin:2023qbv,Andrzej:2025}, this fast decay may be attributed to an inappropriate choice of the initial quantum state of the oscillon. In particular, the authors argued that the calculation in \cite{Hertzber:2010} implicitly assumes that the oscillon is in a coherent state which is not the appropriate quantum ground state. Instead, they proposed a construction in which the oscillon state is obtained by applying a displacement operator to a squeezed state, $\lvert 0\rangle_0$. This squeezed state is defined by the conditions $
    \pi_0 |0\rangle_0 = b_k |0\rangle_0 = 0, \quad \hat{\epsilon} |0\rangle_0 = \epsilon |0\rangle_0\,,$
where $\pi_0$ is the oscillon velocity operator, $b_k$ is the annihilation operator associated with a Floquet mode, and $\hat{\epsilon}$ is the oscillon amplitude operator. The resulting squeezed state is then used to construct the full quantum oscillon state, which is periodic at leading order in the coupling constant of the potential.

An important question that remains open is the actual quantum lifetime of an oscillon, how it can be estimated, and how it compares with its classical lifetime. To address this question, we first review particle production through the Schwinger mechanism in a time-dependent electric field \cite{Schwinger:1951}. The probability of pair production through the Schwinger effect has been extensively studied in the literature \cite{Popov:1971ff,Affleck:1981bma,Dunne:2005sx,Dunne:2006st}. In particular, considering a homogeneous oscillating electric field, we introduce a characteristic timescale defined as the time required for the energy carried by the produced particles to equal the energy initially stored in the electromagnetic field. This time scale can indeed be larger than the fundamental time scale. 

Following this analogy, we analyze later the case of the oscillon, and propose that the quantum pair creation from background fields is the correct framework to study the quantum lifetime of the oscillon. Specifically, we assume a sufficiently large oscillon, in such a way that the details of the profile can be neglected as a first approximation. Thus, we regard the background oscillon as a homogeneous configuration of a given size. By perturbing around the classical solution and separating the oscillon from the perturbative particle, we determine an effective action for the perturbative particle, whose effective mass is time-dependent. This time-dependent effective mass is known to induce particle pair production. This phenomenon has been investigated in cosmological settings, where a scalar field theory with a given mass in an expanding background can be recast as a scalar field theory in Minkowski space with an effective time-dependent mass. This mechanism presents many analogies with the Schwinger effect, and can be treated through the worldline instanton formalism. A recent derivation can be found in \cite{Alexeev:2025}. In this work, we adopt this technique to determine the pair-production rate per unit of time and volume. By combining that pair-production rate with the oscillon's characteristic parameters, we define the timescale required for quantum particle production to generate an amount of energy equal to that stored in the oscillon. We propose this timescale as an estimate of the quantum lifetime of the oscillon. 

The paper is organized as follows. In Sec.~\ref{sec:Schwinger}, we review the Schwinger effect in the presence of a spatially homogeneous, oscillating electric field and introduce a characteristic quantum timescale for this process. In Sec.~\ref{sec:oscillon}, we review the Fodor expansion for small-amplitude oscillons and introduce the effective theory describing perturbations around the oscillon ground state. In Sec.~\ref{sec:worldline}, we discuss the worldline instanton formalism for studying particle–antiparticle pair production induced by a time-dependent source. In Sec.~\ref{sec:LifespanNew}, we estimate the quantum lifetime of an oscillon and apply our results to the reversed $\phi^4$ model as an illustrative example. We also compare the quantum lifetime with the classical lifetime and the characteristic oscillation timescale in $1+1$ dimensions for the Fodor oscillon solution. Finally, Sec.~\ref{sec:conclusion} presents our conclusions.

\section{A prelude: electric field oscillation and pair production}
\label{sec:Schwinger} 

As a prelude, we consider a configuration that is not strictly speaking an oscillon, i.e., a long-lived, spatially localized, approximately periodic solution of the equations of motion, although it shares some similarities with oscillons. Specifically, we consider the Schwinger effect in the presence of a time-dependent electric field in $3+1$ dimensions. This phenomenon has been extensively studied in the literature, and its quantum particle-production mechanism is well understood \cite{Schwinger:1951,Popov:1971ff,Affleck:1981bma,Dunne:2005sx,Dunne:2006st}.

Let us assume a time oscillating electric field in a fixed direction
\begin{equation}
    \vec{E} = E_0 \cos{\omega t}\,\hat{z} \,.
\end{equation}
We treat the electric field as a prescribed external background, whose time dependence is maintained by external sources. The electric field can induce the spontaneous creation of particle–antiparticle pairs of mass $m$ and opposite charges $\pm |q|$ with a certain probability per unit time and unit volume. This process is controlled by the so-called Keldysh parameter \cite{Keldysh:1965ojf}
\begin{equation}
  \gamma =  \dfrac{m \omega}{|q| E_0} \,.
\end{equation}
The value of $\gamma$ characterizes the transition between the nonperturbative Schwinger tunneling regime $(\gamma \ll 1)$ and the multiphoton pair-production regime $(\gamma \gg 1)$. An elegant approach to obtain this result is through the worldline instanton formalism, which allows us to determine both the leading exponential contribution, governed by the instanton action, and the corresponding fluctuation prefactor \cite{Dunne:2006st,Dunne:2005sx}.
 
The Keldysh parameter also has a geometrical interpretation in the worldline instanton formalism, as it controls the shape of the instanton trajectory in Euclidean spacetime. In the limit $\gamma\ll 1$, the instanton is approximately circular, with radius 
\begin{equation}
R=\frac{m}{|q|E_0},
\end{equation}
and its corresponding Euclidean action is
\begin{equation}
S_E=\frac{\pi m^2}{|q|E_0}.
\end{equation}
In this limit, the instanton radius is much smaller than the characteristic timescale of the electric field, $R\ll 1/\omega$. Consequently, the field can be regarded as approximately constant along the instanton trajectory. On the other hand, the instanton trajectory becomes increasingly elongated in the Euclidean time direction as $\gamma$ increases. In particular, the instanton action for $\gamma \gg 1$ reads as
\begin{equation}
    S_E = \dfrac{4m}{\omega}\left[\log\left(4\gamma\right) - 1 \right]\,,
\end{equation}

The scalar pair-production rate per unit time and unit volume takes different forms in the two limiting regimes. In the tunneling regime, $\gamma\ll 1$, it is given by \cite{Dunne:2006st}
\begin{equation}\label{eq:Tunnelling}
    \Gamma|_{\gamma \ll 1} \simeq  \dfrac{\sqrt{2}(|q| E_0)^{5/2}}{8 \pi^4 m}  \exp\left[-\dfrac{\pi m^2 }{|q| E_0}\right] \,.
\end{equation}
The exponential suppression is governed by the Schwinger critical field strength, $E_{\mathrm{Sch}} \simeq \frac{m^2}{|q|}$, so that pair production is strongly suppressed when $E_0\ll E_{\mathrm{Sch}}$. In the opposite limit, $\gamma\gg 1$, the pair-production rate is instead given by \cite{Dunne:2006st}
\begin{equation}
    \Gamma|_{\gamma \gg 1} \simeq  \frac{m^{3/2}\omega^{5/2}}{16\sqrt{2} \pi^{5/2} [\log{(4\gamma)}]^{3/2}}  \left(\frac{e}{4\gamma}\right)^{\frac{4m}{\omega}}\,. 
\end{equation}
Here, the factor $4m/\omega$ reflects the multiphoton nature of the process, since approximately $2m/\omega$ quanta of frequency $\omega$ are required to produce a particle–antiparticle pair with a total energy of $2m$. Having established the pair-production rate in both regimes, we can now use this result to estimate the timescale at which the produced particles begin to affect the source sustaining the electric field. Hence, this timescale should be regarded as a backreaction time. To this end, consider a spatial volume $V$. Since $\Gamma$ is the probability per unit time and unit volume for pair production, the average time required for a single pair-production event within this volume is $\Delta t_{\mathrm{pair}}=\frac{1}{\Gamma V}$. On the other hand, for an oscillating electric field $E(t)=E_0\cos(\omega t)$, the time-averaged energy stored in the same volume is
\begin{equation}
    \langle U\rangle
    =\frac{V}{2}\langle E^2(t)\rangle
    =\frac{E_0^2}{4}V\,.
\end{equation}
Assuming that each produced particle–antiparticle pair initially carries an energy $2m$, the number of pairs required for their total energy to become comparable to the energy stored in the electric field is $N_{\mathrm{pair}}=\frac{\langle U\rangle}{2m}$. We can therefore estimate the corresponding timescale as the time required to produce this number of pairs
\begin{equation}\label{eq:Backreaction}
    T\equiv N_{\mathrm{pair}}\Delta t_{\mathrm{pair}}
    =\frac{E_0^2}{8m\Gamma}\,.
\end{equation}
For $\gamma \ll 1$, this time scale is given by
\begin{equation} 
T|_{\gamma \ll 1}  \propto \dfrac{1}{|q|^{5/2}E_0^{1/2}}  \exp\left[\dfrac{\pi m^2}{|q| E_0}\right]\,.
\end{equation}
We can analyze the behavior of this expression at the boundaries of the regime of validity of the locally constant field approximation. At the upper end, when $E_0\sim E_{\mathrm{Sch}}$, the exponential suppression is no longer large, and the backreaction timescale approaches the fundamental scale $T \sim \frac{1}{|q|^2 m}$. Extrapolating the tunnelling expression \eqref{eq:Tunnelling} towards the boundary $\gamma\sim1$, which corresponds to $E_0\sim m\omega/|q|$, we estimate $T\sim \frac{1}{|q|^2m} \sqrt{m/\omega}\exp\left(\frac{\pi m}{\omega}\right)$. In this case, both the exponential contribution and the prefactor enhance the backreaction timescale, making it much larger than the fundamental timescale. On the other hand, for weak electric fields, corresponding to $\gamma\gg 1$, the backreaction time scales as 
\begin{equation}\label{eq:MultiPhoton}
    T|_{\gamma \gg 1}\propto\gamma^{\frac{4m}{\omega}-2}[\ln(4\gamma)]^{3/2}\,.
\end{equation}
This expression increases with $\gamma$, indicating that particle production becomes less efficient at extracting energy from the background field.

The previous analysis shows how a quantum production rate can be used to estimate the timescale over which quantum effects become relevant for the dynamics of an oscillating background. We will now apply the same physical reasoning to the quantum decay of oscillons, since their quantum fluctuations can induce particle production. We will use the corresponding quantum production rate to estimate the timescale over which the energy loss becomes significant, which should provide an estimate of the quantum lifetime of the oscillon. Specifically, we will provide an estimate of the quantum lifetime by following an approach analogous to that used to define the backreaction timescale.

\section{The oscillon and its  decay}
\label{sec:oscillon}

Let us consider the following scalar field theory in $(D+1)-$dimensions
\begin{equation}\label{eq:Action}
    S[\phi] = \int_{\mathbb{R}^{D +1}}d^Dx\, dt \left(\dfrac{1}{2}\partial_{\mu}\phi\partial^{\mu}\phi - \dfrac{1}{2}m^2 \phi^2 - V_I(\phi)\right)\,, \quad V_I(\phi) = \sum_{i = 2} \dfrac{g_i}{i+1}\phi^{i+1}\,,
\end{equation}
where $g^{\mu\nu} = \text{diag}(+,-,\ldots,-)$ and $V_I(\phi)$ is a polynomial self-interaction potential. Therefore, the vacuum is located at $\phi = 0$, and, for suitable choices of the interaction potential, the equation of motion admits oscillons. Following the perturbative approach developed in the literature \cite{Fodor:2008}, small-amplitude oscillon solutions can be constructed by introducing an expansion in a small parameter $\epsilon$
\begin{equation}
    \phi_{\mathrm{osc}}(\vec{x},t) = \sum_{n = 1}^{\infty} \epsilon^n\phi_n(\vec{x},t)\,, 
\end{equation}
where new spatial and temporal coordinates are introduced
\begin{equation}
    \xi_i =  \epsilon\, x_i\,, \quad \tau = \omega(\epsilon)\,t\,,
\end{equation}
with $\omega(\epsilon) = m\sqrt{1 - \epsilon^2}$. For small-amplitude oscillons to exist, the constant
\begin{equation} \label{eq:Lambda_F}
    \lambda_F = \dfrac{5g_2^2}{6m^2} - \dfrac{3g_3}{4}\,,
\end{equation}
must be positive \cite{Fodor:2008}. At lowest order, the oscillon profile in the original coordinates reads as
\begin{equation}
    \phi_{\mathrm{osc}}(\vec{x},t) \approx \epsilon f(\vec{x};\epsilon)\cos(\omega(\epsilon)\,t) + \mathcal{O}(\epsilon^2)\,,
\end{equation}
where $f(\vec{x};\epsilon)$ is the solution of the equation 
\begin{equation}
    \Delta f - (m\epsilon)^2f + \epsilon^2\lambda_F f^3 = 0\,.
\end{equation}
Remarkably, in one spatial dimension, this equation admits a unique solution that vanishes asymptotically, which can be obtained analytically \cite{Fodor:2008}
\begin{equation}\label{eq:Fodor_1D}
    \phi_{\mathrm{osc}}(x,t) \approx \epsilon\, m \sqrt{\dfrac{2}{\lambda_F}}\operatorname{sech}(m\epsilon x)\cos\left(m\sqrt{1 - \epsilon^2}\, t\right)\,.
\end{equation}
In contrast, in higher dimensions, the spatially bounded radially symmetric solutions are only known numerically. Moreover, apart from the ground-state solution, additional excited solutions also exist.

It is important to emphasize that the perturbative expansion described above does not provide an exact solution of the full equations of motion although it is exact order by order in the parameter $\epsilon$. As discussed in \cite{Segur:1987}, an exact oscillon solution necessarily contains an exponentially small radiative contribution. This contribution generates outgoing radiation and, consequently, is responsible for the gradual decay of the oscillon. In particular, the energy loss in one spatial dimension is given by \cite{Fodor:2009}
\begin{equation}
    \dfrac{dE}{dt} =-4\bar{n}\sqrt{\bar{n}^2 - 1}\nu_n^2 \exp\left[-\dfrac{\pi\sqrt{\bar{n}^2 - 1}}{\epsilon}\right]\,,
\end{equation}
where $\bar{n} = 2$ for asymmetric potentials and $\bar{n} = 3$ for symmetric potentials. Here, $\nu_n$ accounts for the amplitude of the emitted radiation. Remarkably, the exponential dependence on $1/\epsilon$ reflects the non-perturbative nature of the classical radiation process. The corresponding characteristic classical lifetime is therefore estimated as
\begin{equation}\label{eq:Classical_Decay}
    T_{\mathrm{osc}}^C = \dfrac{E_{\mathrm{osc}}}{\left|dE/dt\right|} = \dfrac{E_{\mathrm{osc}}}{4\bar{n}\sqrt{\bar{n}^2 - 1}\nu_n^2} \exp\left[\dfrac{\pi\sqrt{\bar{n}^2 - 1}}{\epsilon}\right]\,.
\end{equation}

In this work, we are interested in the quantum lifespan of oscillons. To this end, we adopt a semiclassical approach in which the oscillon $\phi_{\mathrm{osc}}(\vec{x},t)$ is treated as a classical background, while quantum effects are introduced through fluctuations $\delta\phi(\vec{x},t)$ around this configuration. Then, the action \eqref{eq:Action} expands as follows
\begin{equation}
    S[\phi_{\mathrm{osc}}(\vec{x},t) + \delta\phi(\vec{x},t)] = S[\phi_{\mathrm{osc}}] + S_2[\phi_{\mathrm{osc}},\delta\phi] + \mathcal{O}(\delta\phi^3)\,,
\end{equation}
where we have imposed that $S_1[\phi,\delta\phi] = 0$, because the background oscillon is a solution of the field equation. The second order term in the perturbations can be written as
\begin{equation}
    S_2[\phi,\delta\phi] = \int_{\mathbb{R}^{D +1}}d^Dx\, dt \left(\dfrac{1}{2}\partial_{\mu}\delta\phi\partial^{\mu}\delta\phi - \dfrac{1}{2}(m^2 + V_I''(\phi_{\mathrm{osc}}))\delta\phi^2\right)\,.
\end{equation} 
Note that this contribution defines the model of a particle
\begin{equation}\label{eq:Effec_Lag}
    \mathcal{L}_{\mathrm{eff}} = \dfrac{1}{2}\partial_{\mu}\delta\phi\partial^{\mu}\delta\phi - \dfrac{1}{2}m_{\mathrm{eff}}^2\delta\phi^2\,,
\end{equation}
with an effective mass
\begin{equation}
    m_{\mathrm{eff}}^2(\vec{x},t) = m^2 + V_I''(\phi_{\mathrm{osc}})\,.
\end{equation}
In general, the effective mass depends on both spatial and temporal coordinates through the classical oscillon background. However, to simplify the analysis and obtain an analytically tractable description, from now on we approximate the oscillon by a spatially homogeneous, periodically oscillating background
\begin{equation}\label{eq:Approx_Oscilon}
    \phi_{\mathrm{osc}}(t) \approx A \cos(\omega t)\,.
\end{equation}
This approximation is motivated by the fact that, in the limit of sufficiently small amplitudes, the characteristic spatial extent of the Fodor oscillon becomes much larger than the characteristic length scale associated with the field mass. Consequently, the spatial profile slowly varies around the center of the oscillon. Thus, within the central region of the oscillon, the spatial dependence can be neglected at leading order. This approximation leads to a description analogous to the oscillating electric-field background introduced in Sec. \ref{sec:Schwinger}. The resulting effective model, in which the perturbations acquire a time-periodic effective mass, provides the framework for studying the quantum decay of the oscillon. To determine the corresponding $\delta\phi$ particle-production rate, we employ the worldline instanton formalism.  

\section{Wordline instanton formalism}
\label{sec:worldline}

The vacuum persistence amplitude for the scalar field defined by \eqref{eq:Effec_Lag} can be written as follows 
\begin{equation}\label{eq:Vacuum_Persistance}
 \langle 0, \text{out} \mid 0, \text{in}\rangle = e^{i W} = \mathcal{N}(\text{det}'\Delta)^{-1/2}\,,
\end{equation}
where $W$ is the one-loop effective action, $\mathcal{N}$ is a normalization constant, and $\Delta = -(\partial_{\mu}\partial^{\mu} + m_{\mathrm{eff}}^2(t))$ is the Klein-Gordon operator. Using that $(\text{det}'\Delta)^{-1/2} = \text{exp}(-\frac{1}{2}\text{Tr}'\log \Delta)$, the effective action can be written in terms of the Schwinger parameter $T$ as 
\begin{equation}\label{eq:iW}
    iW = \dfrac{1}{2}\int_{0}^{\infty} \dfrac{dT}{T}\int_{\mathbb{R}^{D +1}} dt\,d^Dx\, \langle x^{\mu} \mid \text{exp}(- T H)\mid x^{\mu}\rangle\,,
\end{equation}
where $H = \dfrac{1}{2}\partial_{\mu}\partial^{\mu} + \dfrac{1}{2}m_{\mathrm{eff}}^2(t) = \dfrac{1}{2}\hat{p}_{\mu}\hat{p}^{\mu} + \dfrac{1}{2}m_{\mathrm{eff}}^2(t)$ is the Hamiltonian. As the effective mass does not depend on the spatial coordinates, it is useful to introduce a complete set of momentum eigenstates and reduce \eqref{eq:iW} to 
\begin{equation}
    iW = \dfrac{1}{2}\int_{\mathbb{R}^D}d^Dx \int_{\mathbb{R}^D}\dfrac{d^Dp}{(2\pi)^D} \int_{0}^{\infty} \dfrac{dT}{T}\int_{\mathbb{R}} dt\, \langle t \mid \text{exp}(- T H_p)\mid t\rangle\,,
\end{equation}
where the momentum-space Hamiltonian is $H_p = \dfrac{1}{2}p_0^2 - \dfrac{1}{2}E_p^2(t)$ and the instantaneous energy is given by 
\begin{equation}
    E^2_p(t) = p^2 + m_{\mathrm{eff}}^2(t)\,.
\end{equation}
Finally, the matrix element can be recast as  a path integral for a particle moving in $D$ spatial dimensions
\begin{equation}\label{eq:iW_SaddlePoint}
    iW = \dfrac{1}{2}\int_{\mathbb{R}^D}d^Dx \int_{\mathbb{R}^D}\dfrac{d^Dp}{(2\pi)^D} \int_{0}^{\infty} \dfrac{dT}{T} \oint \mathcal{D}t\, \exp\left[ - \int_{0}^{1} d\tau \left(-\dfrac{1}{2 T}\dot{t}^2 + \dfrac{T}{2}E^2_p(t) \right)\right]\,,
\end{equation}
where the dot represents the derivative with respect to $\tau$. Here, the integral in the exponent is referred to as the worldline action.

As a first approximation, let us assume that the worldline action is large. Thus, we can perform the integral over the Schwinger time using the saddle-point approximation \cite{Alexeev:2025}
\begin{equation}\label{eq:W_Saddle}
    iW =  \dfrac{1}{2}\sqrt{\dfrac{\pi}{2}}\int_{\mathbb{R}^D}d^Dx \int_{\mathbb{R}^D}\dfrac{d^Dp}{(2\pi)^D} \oint \mathcal{D}t\, \dfrac{e^{-S_{\star}[t]}}{\sqrt{S_{\star}[t]}}\,,
\end{equation}
where
\begin{equation}
    S_\star[t] = \sqrt{-\int_{0}^1 d\tau (\dot{t})^2}\sqrt{\int_{0}^1 d\tau E_p^2(t)}\,,
\end{equation}
is the wordline action evaluated at the saddle point
\begin{equation}
    T_\star[t] = \dfrac{\sqrt{-\int_{0}^1 d\tau (\dot{t})^2}}{\sqrt{\int_{0}^1 d\tau E_p^2(t)}}\,.
\end{equation}
Following \cite{Alexeev:2025}, we include an additional factor of $1/2$ in the prefactor, adopting the prescription for saddles lying on the positive real Schwinger-parameter axis. For complex saddles, the corresponding prefactor may differ and would require a separate analysis of the integration contour. The configurations extremizing the worldline action satisfy the equation of motion
\begin{equation}
    \Ddot{t} + \dfrac{1}{2}\dfrac{dE^2_{p}}{dt}T_\star^2[t] = 0\,,
\end{equation}
and are known as worldline instantons. The first integral of this equation shows that these trajectories have vanishing conserved energy in the corresponding effective one-dimensional mechanics
\begin{equation}\label{eq:Cons_Energy}
    (\dot{t})^2 + E_p^2(t)T_\star^2[t] = 0\,.
\end{equation}
Along the real-time axis, this equation does not admit real trajectories. We must therefore analytically continue the trajectories to the complex plane and introduce the complex coordinate $\Tilde{t} = t + i x_4$. Since our trajectories are close loops, there are points where the complex trajectory reverses its motion. These turning points are defined by
\begin{equation}\label{eq:turning_point}
    E_p^2(\Tilde{t}^\star) = p^2 + m_{\mathrm{eff}}^2(\Tilde{t}^\star) = 0\,.
\end{equation}
This condition is standard in the WKB interpretation of particle production, where the turning points correspond to complex zeros of the instantaneous frequency squared. These points are branch points of the complex frequency, around which the positive and negative frequency WKB solutions are analytically connected \cite{Berry:1972}. The resulting connection between the two frequency branches determines the Bogoliubov mixing and, consequently, the particle production. In our context, the worldline instantons involved in particle production are then complex classical trajectories connecting appropriate turning points.

In order to compute the path integral in \eqref{eq:W_Saddle}, we consider the perturbation of the wordline instanton $\tilde{t}(\tau) = t_{\mathrm{inst}}(\tau) + \delta t(\tau)$ with average values
\begin{equation}
    \int_{0}^{1}d\tau \,t_{\mathrm{inst}}(\tau) = t\,, \quad \int_{0}^{1}d\tau \,\delta t(\tau) = 0\,.
\end{equation}
This decomposition separates the translational zero mode, associated with the overall position of the worldline and parametrized by $t$, from the non-zero modes describing fluctuations around the background trajectory. Assuming this expansion, the expression \eqref{eq:W_Saddle} can be recast as
\begin{equation}
        iW =  \dfrac{1}{2}\sqrt{\dfrac{\pi}{2}}\int_{\mathbb{R}^D}d^Dx \int_{\mathbb{R}^D}\dfrac{d^Dp}{(2\pi)^D} \int_{\mathbb{R}}dt\, e^{ -S_{\star}[t_{\mathrm{inst}}]}\oint \mathcal{D}\delta t\, \dfrac{e^{-(S_{\star}[t_{\mathrm{inst}} + \delta t] - S_{\star}[t_{\mathrm{inst}}])}}{\sqrt{S_{\star}[t_{\mathrm{inst}} + \delta t] }}\,.
\end{equation}
The integral over $t$ can be performed evaluated using the saddle-point approximation retaining terms up to quadratic order in the fluctuations. At this order, we keep the dependence on $\delta t$ only in the exponent, approximating $1/\sqrt{S_{\star}[t_{\mathrm{inst}} + \delta t]} \approx 1/\sqrt{S_{\star}[t_{\mathrm{inst}}]}$. The resulting functional integral over the fluctuations is Gaussian and can therefore be evaluated in terms of the determinant of the corresponding fluctuation operator $M$. This determinant is normalized with respect to the corresponding free fluctuation operator $M_0$, yielding a ratio of functional determinants \cite{Alexeev:2025}
\begin{equation}\label{eq:iW_Gauss}
    iW =
    \dfrac{V}{4}
    \int \dfrac{d^Dp}{(2\pi)^D}
    \sum_{\text{saddles}}
    \dfrac{1}{n}
    e^{-S_\star[t_{\mathrm{inst}}]}
    \xi_{\mathrm{Gauss}}\sqrt{
        \dfrac{\det{}' M_0}{\det{}' M}
    }\,,
\end{equation}
where the primes denote that the zero mode has been removed, and $\xi_{\mathrm{Gauss}}$ is the phase of the Gaussian integration of the fluctuations. The fluctuation operator reads as \cite{Alexeev:2025}
\begin{equation}
M(\tau,\tau') = M_{\mathrm{loc}}+M_{\mathrm{nl}}
=
\left[
-\dfrac{1}{T_\star^2}
\dfrac{d^2}{d\tau^2}
-\Omega^2(\tau)
\right]\delta(\tau-\tau') +
\dfrac{4}{S_\star T_\star^3}
\ddot{ t}_{\mathrm{inst}}(\tau)
\ddot{ t}_{\mathrm{inst}}(\tau')\,,
\end{equation}
and the free fluctuation operator as
\begin{equation}
    M_0(\tau,\tau') = - \dfrac{1}{T_\star^2}
    \dfrac{d^2}{d\tau^2}\delta(\tau-\tau')\,.
\end{equation}
Here, $\Omega^2(\tau)$ corresponds to the effective frequency along the instanton trajectory
\begin{equation}\label{eq:Effective_Frequency}
    \Omega^2(\tau) =  \left. \dfrac{1}{2}\dfrac{d^2m_{\mathrm{eff}}}{dt^2} \right|_{t_{\mathrm{inst}}(\tau)}\,.
\end{equation}

The connection between the one-loop effective action and particle production is established through the vacuum persistence amplitude. Taking the squared modulus of the vacuum persistence amplitude \eqref{eq:Vacuum_Persistance}, we obtain
\begin{equation}
    |\langle 0, \text{out} \mid 0, \text{in}\rangle|^2 =e^{-2\operatorname{Im}[W]}\,.
\end{equation}
Thus, the imaginary part of the one-loop effective action encodes the probability of particle production: whenever $\operatorname{Im}[W]\neq 0$, the vacuum persistence probability is smaller than unity, which indicates the production of particle-antiparticle pairs. We will show in Sec.~\ref{sec:LifespanNew} that we can investigate the quantum lifetime of the oscillon if we can determine the imaginary part of the one-loop effective action. To do so, we will introduce an estimate of the quantum lifetime based on the energy balance between the initial energy stored in the oscillon and the energy transferred to the particle-antiparticle pairs produced from the vacuum.

\section{Quantum lifetime}\label{sec:LifespanNew}

The particle-production rate per unit volume and unit time can be obtained from the vacuum persistence probability as follows
\begin{equation}
    |\langle 0, \text{out} \mid 0, \text{in}\rangle|^2 =e^{-2\operatorname{Im}[W]}
    =e^{-\Gamma \Delta T V_\mathrm{osc}}\,,
\end{equation}
where $\Gamma$ is the particle-production rate per unit volume and unit time, $\Delta T$ is the observation time and $V_\mathrm{osc}$ is the oscillon volume. Consequently,
\begin{equation}
\Gamma = \dfrac{2\text{Im}[W]}{\Delta TV_\mathrm{osc}}\,.
\end{equation}
Assuming that the produced particles are approximately at rest, the energy transferred to a pair of particles of mass $m$ per unit time and unit of volume is $2m\Gamma$. To estimate the energy initially stored in the oscillon, we consider the spatially homogeneous approximation and average its energy density over one oscillation period. Hence, the energy stored in an oscillon of volume $V$ is
\begin{equation}
    E_{\mathrm{osc}} = V_{\mathrm{osc}}\langle\rho_{\mathrm{osc}}\rangle\,.
\end{equation}
Following the strategy introduced in Sec.~\ref{sec:Schwinger} in the context of the Schwinger effect, we estimate the quantum oscillon lifespan $T_{\mathrm{osc}}$ by requiring that the energy transferred to the produced particle pairs becomes comparable to the initial energy stored in the oscillon. This condition leads to
\begin{equation}\label{eq:Lifespan}
    T^Q_{\mathrm{osc}}
    = \dfrac{\langle\rho_\mathrm{osc}\rangle}{2m\Gamma}\,.
\end{equation}
A large value of $T_{\mathrm{osc}}^Q$ indicates that quantum particle production extracts energy from the oscillon at a slower rate compared to its initial energy, implying greater stability against quantum decay. The expression \eqref{eq:Lifespan} provides a general estimate of the quantum lifetime, with its specific value depending on the model under consideration.

\subsection{A simple example: The reversed $\phi^4$ model}

As a first application of the above framework, we apply it to a specific model. Let us analyze the interaction potential $V_I(\phi) = -\frac{\lambda}{4}\phi^4$, commonly referred to as the reversed $\phi^4$ potential  \cite{Oles:2023,Campos:2026}. In this example, the instantaneous energy is given by
\begin{equation}\label{eq:Instantaneos_Energy_Phi4}
    E_p^2(t) = p^2 + m^2 - 3\lambda A^2\cos^2(\omega t)\,,
\end{equation}
and the corresponding complex turning points are 
\begin{equation}
    \tilde{t}_j^\star = t_j \pm x_4^{\pm} = \dfrac{1}{\omega}\left(j\pi  \pm i \operatorname{arcosh}{\sqrt{\dfrac{p^2 + m^2}{3 \lambda A^2}}}\right)\,, \quad j \in \mathbb{Z}\,.
\end{equation}
These turning points form complex-conjugate pairs. We therefore choose a vertical (imaginary) contour connecting the two turning points of a given pair. Due to the periodicity of the classical background, all such pairs are equivalent and yield the same exponential suppression factor. Remarkably, the energy conservation presented in \eqref{eq:Cons_Energy} allows us to write the instanton action associated with the $j$-th particle-production event as \cite{Alexeev:2025}
\begin{equation}
    S_{inst,j} = 2\int_{x^-_4}^{x^+_4} dx_4 E_p(t_j + i x_4)\,. 
\end{equation}
In our case, the wordline instanton action is
\begin{eqnarray}\label{eq:inst_action_phi4}
    S_{inst,j} &=& 2 \int_{x_4^{-}}^{x_4^+} \sqrt{p^2 + m^2 - 3 \lambda A^2 \cosh^2(\omega\, x_4)}\,dx_4\,,\nonumber\\
    &=& \dfrac{4 \sqrt{p^2 + m^2}}{\omega}\left[K\left(1 - \dfrac{3\lambda A^2}{p^2 + m^2}\right) - E\left(1 - \dfrac{3\lambda A^2}{p^2 + m^2}\right)\right]\,, \quad j \in \mathbb{Z}\,.
\end{eqnarray}
Here, $K(k)$ and $E(k)$ are the complete elliptic integrals of first and second kind, respectively. This expression is real and strictly positive provided that $0 < 3\lambda A^2 \leq p^2 + m^2$. Although the instanton action can be determined without explicitly constructing the instanton trajectory, the latter is needed to evaluate the fluctuation operator around the saddle point.

For an instanton connecting the two complex-conjugate turning points associated with the $j$-th production event, $t_{\mathrm{inst},j}(\tau) = t_j \pm i x_4(\tau)$, the imaginary coordinate satisfies \cite{Alexeev:2025}
\begin{equation}
\begin{aligned}
    \tau(x_4) &= \frac{1}{T_\star}\int_{x_4}^{x_4^+}
    \frac{dy}{E_p(t_j+iy)}\,, \quad\quad\quad \tau \leq \frac{1}{2}\,,\\
    \tau(x_4) &= \frac{1}{2}+\frac{1}{T_\star}\int_{x_4^-}^{x_4}
    \frac{dy}{E_p(t_j+iy)}\,, \quad \tau > \frac{1}{2}\,,
\end{aligned}
\end{equation}
where the saddle point on the Schwinger parameter is written as
\begin{equation}
    T_{\star} = 2\int_{x_4^-}^{x_4^+} \dfrac{dy}{E_p(t+iy)}\,.
\end{equation}
For the inverted $\phi^4$ model, the saddle point and the imaginary component of the instanton trajectory can be computed analytically
\begin{eqnarray}
    T_{\star} &=& \dfrac{4}{\omega \sqrt{p^2 + m^2}}K\left(k\right)\,,\label{eq:T_star}\\
    x_4(\tau) &=& \dfrac{1}{\omega}\operatorname{arcth}\left(\sqrt{k}\operatorname{sn}\left(K\left(k\right)(1-4\tau)\mid k\right)\right)\,\label{eq:x4},
\end{eqnarray}
where $k = 1 - \dfrac{3\lambda A^2}{p^2 + m^2}$. These results allow us to evaluate the effective frequency \eqref{eq:Effective_Frequency} on the instanton trajectory 
\begin{equation}\label{eq:Omega_phi4}
    \Omega^2(\tau) = 3\lambda A^2\omega^2 \cosh(2\omega x_4(\tau)) = 3\lambda A^2\omega^2 \dfrac{1+k\operatorname{sn}^2\left(K(k)(1-4\tau)\mid k\right)}{1-k\operatorname{sn}^2\left(K(k)(1-4\tau)\mid k\right)}\,.
\end{equation}

We are now in a position to evaluate the one-loop effective action \eqref{eq:iW_Gauss}. This requires computing the ratio of the functional determinants of the fluctuation operators around the instanton and the trivial background. Remarkably, we can compute this ratio analytically for the reversed $\phi^4$ model. However, given the length of the calculation, we present the details of this calculation in Appendix \ref{ap:Appendix}. The resulting determinant ratio yields
\begin{equation}
    iW =
    \dfrac{V}{4}
    \int \dfrac{d^Dp}{(2\pi)^D}
    \sum_{\text{saddles}}
    \dfrac{(-1)^n}{n}
    e^{-S_\star[t_{\mathrm{inst}}]}
    \,.
\end{equation}
Although we have considered only the single-instanton solution in \eqref{eq:inst_action_phi4}, the instanton trajectory can connect the same pair of turning points multiple times for each particle-production event. In particular, a configuration involving $n$ bounces has an action  
$S_\star[t_{\mathrm{inst}}] = n S_{\mathrm{inst},j}$, as explained in \cite{Alexeev:2025}. Then, summing over the contributions from all $n$-instanton configurations gives the following expression
\begin{equation} \label{eq:Final_Im_W}
    \operatorname{Im}[W] = - iW =
    \dfrac{V}{4}
    \int \dfrac{d^Dp}{(2\pi)^D}
    \sum_{j}\log\left(1 + e^{-S_{\mathrm{inst},j}} \right)
    \,.
\end{equation}
We want to remark that this expression is exact and provides a resummation of the multi-instanton contributions. However, the integral over the momentum and the sum over the production events must be evaluated numerically. Nevertheless, we can determine the leading-order contribution to \eqref{eq:Final_Im_W} by considering a single production event, $j = 1$, and assuming that $S_{\mathrm{inst}} \gg 1$. Hence, we can approximate the logarithm at leading order as $\log(1 + e^{- S_{\mathrm{inst}}}) \approx e^{- S_{\mathrm{inst}}}$. Since the integral only depends on the modulus of the momentum, we can reduce \eqref{eq:Final_Im_W} to 
\begin{equation}\label{eq:Approximation}
    \text{Im}[W] = \dfrac{V}{4}\dfrac{\Omega_D}{(2\pi)^D}\int_{0}^{\infty}dp\,p^{D-1}e^{-S_{inst}}\,,
\end{equation}
where
\begin{equation}
    \Omega_D = \dfrac{2\pi^{D/2}}{\Gamma(D/2)}\,,
\end{equation}
is the solid angle of the unit sphere in $D$ dimensions, with $\Gamma(z)$ the gamma function. Note that the instanton action \eqref{eq:inst_action_phi4} increases monotonically with $p$, an the integrand in \eqref{eq:Approximation} is exponentially suppressed at large momenta. The integral is then dominated by small values of the momentum, and we can approximate the instanton action $S_{\mathrm{inst}}$ by its Taylor expansion around $p = 0$. In particular, we can write
\begin{equation}
    e^{-S_{inst}} \approx e^{-S_0}e^{-S_2\, p^2}\left(1 - S_4\,p^4 - S_6\, p^6\right)\,,
\end{equation}
where 
\begin{equation}
    S_n = \dfrac{1}{n!} \left.\dfrac{\partial^n S_{\mathrm{inst}}}{\partial p^n} \right|_{p=0}\,.
\end{equation}
As a result, all the integrals can be recast as Gaussian integrals, where the following identity holds
\begin{equation}
    \int_{0}^{\infty}dp\, p^{D-1+n}e^{-S_2 p^2} = \dfrac{1}{2}S_{2}^{-(D+n)/2}\Gamma\left(\dfrac{D + n}{2}\right)\,.
\end{equation}
Through this approximation, we can simplify \eqref{eq:Approximation} to
\begin{equation}\label{eq:Im_W_Final}
    \text{Im}[W] \approx \dfrac{V}{4}\dfrac{e^{ -S_{0} }}{\left(4\pi S_2\right)^{D/2}}\left[1-\dfrac{D(D+2)}{4}\dfrac{S_4}{S_2^2} - \dfrac{D(D+2)(D+4)}{8}\dfrac{S_6}{S_2^3}\right]\,.
\end{equation}

Having computed an analytically more tractable expression for the imaginary part of the one-loop effective action, we can now derive an explicit formula to estimate the quantum lifetime. By substituting \eqref{eq:Im_W_Final} into \eqref{eq:Lifespan}, the quantum lifetime reads as
\begin{equation}\label{eq:Final_T_Osc_General}
    T^Q_{\mathrm{osc}}
    = \Delta T\dfrac{\langle\rho_\mathrm{osc}\rangle \left(4\pi S_2\right)^{D/2}e^{ S_{0} }}{m\left[1-\dfrac{D(D+2)}{4}\dfrac{S_4}{S_2^2} - \dfrac{D(D+2)(D+4)}{8}\dfrac{S_6}{S_2^3}\right]}\,.
\end{equation}
To apply this expression, we need to fix the observation time $\Delta T$. Since we consider a single instanton contribution to the imaginary part of the effective action in \eqref{eq:Approximation}, we normalize the result over one period of the effective time-dependent background. In our case, since the effective mass given by \eqref{eq:Instantaneos_Energy_Phi4} depends on $\cos^2(\omega t)$, this period is $\Delta T = \pi/\omega$. An interesting feature of our result is the exponential dependence of the quantum oscillon lifetime on the instanton action. In the semiclassical regime, where the instanton action is large, this indicates an exponential suppression of quantum pair production, which could lead to considerably long-lived oscillons. This behavior contrasts with the power-law dependence of the quantum decay rate on the oscillon amplitude found in the small-amplitude regime in \cite{Hertzber:2010}. The difference between these results comes from the different approaches used. While the analysis in \cite{Hertzber:2010} relies on perturbative calculations of quantum radiation around the classical oscillon background, our approach describes particle production through non-perturbative processes captured by the worldline instanton formalism.

\begin{figure}[ht!]
    \centering
    \includegraphics[width=0.55\linewidth]{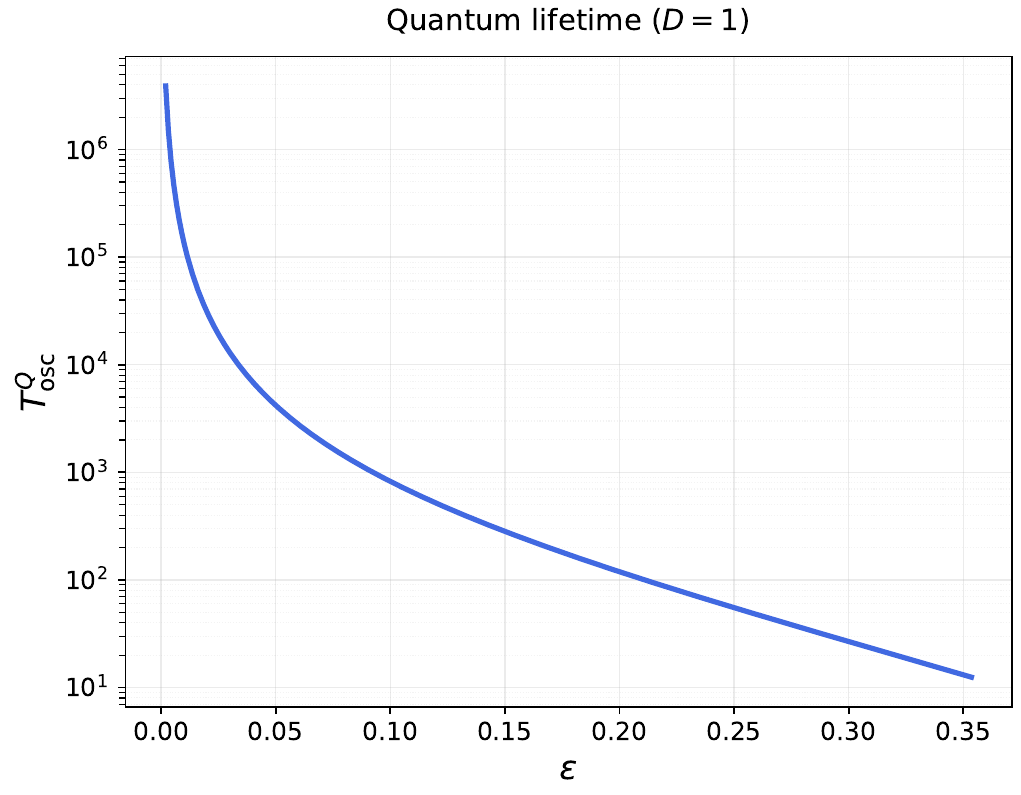}
    \caption{\small Quantum oscillon lifetime as a function of the small-amplitude parameter $\epsilon$ in the reversed $\phi^4$ model. Here, we set $D=1$ and $m=\lambda=1$.}
    \label{fig:Comparison_Lifespan}
\end{figure}

To obtain a completely analytical expression, we consider consider a small-amplitude Fodor oscillon in $D = 1$ spatial dimensions. As discussed in Sec. \ref{sec:oscillon}, the small-amplitude oscillon admits an analytically known profile given by \eqref{eq:Fodor_1D} at leading order. By assuming our spatially independent profile of the oscillon \eqref{eq:Approx_Oscilon}, we identify $A = \epsilon\,m \sqrt{2/\lambda_F}$ and $\omega = m\sqrt{1 - \epsilon^2}$. Moreover, since we are considering the interaction potential $V_{I} = -\lambda\phi^4/4$, the positive constant \eqref{eq:Lambda_F} reads as $\lambda_F = 3\lambda/4$. Finally, using the average over one oscillation period
\begin{equation}
    \langle\sin^2(\omega t)\rangle
    =\langle\cos^2(\omega t)\rangle = \dfrac{1}{2}\,,
    \qquad
    \langle\cos^4(\omega t)\rangle = \dfrac{3}{8}\,,
\end{equation}
we obtain the following average energy density
\begin{equation}\label{eq:Energy}
    \langle\rho_{\mathrm{osc}}\rangle
    = \dfrac{A^2}{4}(\omega^2+m^2)
    - \dfrac{3\lambda A^4}{32} = \frac{4m^4}{3\lambda}\,\epsilon^2(1-\epsilon^2)\,.
\end{equation}
Consequently, the quantum lifespan \eqref{eq:Final_T_Osc_General} is given in terms of the expansion parameter by
\begin{equation}\label{eq:Quantum_Decay}
    T^Q_{\mathrm{osc}}
    = \dfrac{8\pi\sqrt{2\pi}\,m\epsilon^2(1-\epsilon^2)^{1/4}\sqrt{K(1-8\epsilon^2)}e^{ S_{0}(\epsilon)}}{3\lambda\left[1 - F(\epsilon)\right]}\,,
\end{equation}
where
\begin{equation}
    F(\epsilon) = \frac{3\sqrt{1-\epsilon^2}\left[E(1-8\epsilon^2)-K(1-8\epsilon^2)\right]}{32(1-8\epsilon^2)K^2(1-8\epsilon^2)} + \frac{5(1-\epsilon^2)\left[4(-1+4\epsilon^2)E(1-8\epsilon^2)+(3-8\epsilon^2)K(1-8\epsilon^2)\right]}{256(1-8\epsilon^2)^2K^3(1-8\epsilon^2)}\,,
\end{equation}
and
\begin{align}
    S_0(\epsilon) &=
    \dfrac{4}{\sqrt{1 - \epsilon^2}}
    \left[
    K(1-8\epsilon^2) - E(1 - 8\epsilon^2)\right]\,.
\end{align}
The expression \eqref{eq:Quantum_Decay} allows us to examine how the quantum lifetime varies with the small-amplitude parameter $\epsilon$. In Fig.~\ref{fig:Comparison_Lifespan} we show this dependence in the range where $S_{0}$ is positive, that is, when \mbox{$\epsilon \leq 1/\sqrt{8}$}. The plot reveals that the oscillon can undergo thousands of oscillation cycles before eventually decaying. This suggests that the quantum lifetime of small-amplitude oscillon can become significantly large, specially for sufficiently small amplitudes. For relatively large amplitudes, $\epsilon \sim 1/\sqrt{8}$, the action $S_0$ decreases and tends to zero. The possible vanishing of the instanton action is a phenomenon that has already been discussed in the literature in the context of the holographic Schwinger effect \cite{Semenoff:2011,Bolognesi:2013}. Although in that limit our approximation is no longer valid, we can claim that the energy barrier disappears, suggesting that the background configuration becomes unstable and decays quickly.

It is also noteworthy to analyze the small-amplitude regime of our estimate of the quantum lifetime \eqref{eq:Quantum_Decay} in $D=1$ and compare it with the characteristic classical decay time \eqref{eq:Classical_Decay}. For small amplitudes, $\epsilon \ll 1$, the quantum lifespan \eqref{eq:Quantum_Decay} behaves as
\begin{equation}
    T_{\mathrm{osc}}^Q \underset{\epsilon\to 0}{\sim}
    \dfrac{1}{\epsilon^2}
    \sqrt{\ln\left(\dfrac{\sqrt{2}}{\epsilon}\right)}\,,
\end{equation}
expression that is analogous to the multi-photon absorbtion limit for the Schwinger effect \eqref{eq:MultiPhoton}, whereas the classical lifespan \eqref{eq:Classical_Decay} behaves as
\begin{equation}
    T_{\mathrm{osc}}^C \underset{\epsilon\to 0}{\sim}
    \epsilon \exp\left(
    \dfrac{\pi\sqrt{\bar n^2-1}}{\epsilon}
    \right)\,.
\end{equation}
This indicates that quantum pair production provides a much more efficient decay channel than classical radiation for the parameter range considered. Consequently, quantum effects could reduce the lifetime of oscillons that would otherwise remain long-lived classically. Nevertheless, we remark that we have restricted ourselves to compare the lifespan of small-ampitude oscillons described by Fodor's expansion. Whether similar conclusions hold for other classes of oscillons remains an open question.

\section{Summary and conclusions}
\label{sec:conclusion}

In this work, we have developed an approach to describe the quantum decay of oscillons in terms of particle production in a classical background. This problem is closely related to the Schwinger effect, in which charged particle-antiparticle pairs are produced in an external electric field. To this end, we separate the classical background, corresponding to the oscillon, from the quantum fluctuations. As a first approximation, we neglect the spatial dependence of the background, thereby obtaining an effective description of a particle with a time-dependent mass. Having established this effective model, we compute the pair-production probability using the worldline instanton formalism. From the corresponding pair-production rate, we then derive an approximate expression for the quantum lifetime of the oscillon. As a specific application, we apply our approach to a small-amplitude oscillon in $1+1$ dimensions, whose classical properties are well understood. In particular, we consider the reversed $\phi^4$ model. We find that, in this model, the quantum lifetime is generally shorter than the classical one. This indicates that quantum evaporation is the dominant factor during the oscillon decay. Nevertheless, it can still be significantly longer than the fundamental oscillation period. Therefore, its quantum lifespan is not negligible. 

In our analysis, we have focused on small-amplitude oscillons described by Fodor's expansion. Therefore, our results do not allow us to conclude that quantum decay is always dominant over classical decay for other types of oscillons. An especially interesting example is provided by the so-called flat-top oscillons introduced in \cite{Amin2010}. For this family of solutions, the width is a nonmonotonic function of the amplitude, allowing for configurations with approximately constant, large amplitudes and arbitrarily large spatial extensions. Therefore, our approximation of a spatially constant oscillon is also well-motivated in this case. These solutions therefore provide an interesting opportunity to explore regions of parameter space that are not captured by Fodor's small-amplitude expansion. A second interesting direction for future work would be to consider oscillons in gapless theories. As shown in \cite{Dorey:2024}, long-lived oscillons can also exist in massless theories, despite the absence of a mass gap in the linear spectrum, due to the emergence of an effective mass threshold induced by nonlinear effects. As a result, oscillons in these theories require of large amplitudes. Moreover, their energy dissipation is dominated by radiation at the fundamental frequency. Despite this additional radiation channel, oscillons in (3+1) dimensions can be even longer-lived than their massive counterparts. In contrast, in (1+1) dimensions, they decay faster. We consider that exploring the previous examples could provide valuable insight into whether the quantum decay timescale becomes comparable to the classical one in other regimes. This question deserves a deeper investigation that is left for future work.

We have to remark that in the derivation of our quantum lifetime, we made certain  approximations. First, we restricted our analysis of pair production to a time-dependent background. This should be a reasonable approximation for a sufficiently large oscillon. Certainly, for a precise estimate of the pair-production probability the spatial variation should also be considered. Second, we only considered the quadratic interaction with the time-dependent background, and neglected higher-order contributions. Third, we did not address the dynamical evaporation of the oscillon, which requires accounting for the backreaction of the emitted particles on the oscillon. All of these features make a full treatment a more challenging analysis, and a complete treatment is therefore left for future work. In particular, it would be interesting to compare the new estimates of the quantum lifetime with results from fully quantum simulations of the system. A possible approach is the classical-quantum correspondence (CQC) developed in \cite{Vachaspati:2019}, which captures the backreaction of quantum fields on the classical backgrounds.

\appendix

\setcounter{equation}{0}
\renewcommand{\theequation}{\thesection.\arabic{equation}}

\section{Computation of the ratio of functional determinants}\label{ap:Appendix}

In the main text, the one-loop effective action is computed assuming that the worldline action is large. Then, the
integral over the Schwinger time is performed using the saddle-point approximation. By computing the path integral considering a perturbation around the wordline instanton and keeping the dependence on perturbation only in the exponent, it can be verified that the resulting functional integral over the fluctuations
is Gaussian and can therefore be evaluated in terms of the determinant of the corresponding fluctuation
operator $M$. This determinant is normalized with respect to the corresponding free fluctuation operator $M_0$, yielding \cite{Alexeev:2025}
\begin{equation}\label{eq:iW_appendix}
    iW =
    \dfrac{V}{4}
    \int \dfrac{d^Dp}{(2\pi)^D}
    \sum_{\text{saddles}}
    \dfrac{1}{n}
    e^{-S_\star[t_{\mathrm{inst}}]}
    \xi_{Gauss}\sqrt{
        \dfrac{\det{}' M_0}{\det{}' M}
    }\,.
\end{equation}
Here, the primes denote that the zero mode has been removed, and $\xi_{Gauss}$ is the phase of the Gaussian integration of the fluctuations. The integral kernel of the fluctuation operator $M$ can be written as \cite{Alexeev:2025}
\begin{equation}\label{eq:Operator_M}
M(\tau,\tau') = M_{\mathrm{loc}}(\tau,\tau')+M_{\mathrm{nl}}(\tau,\tau')
=
\left[
-\dfrac{1}{T_\star^2}
\dfrac{d^2}{d\tau^2}
-\Omega^2(\tau)
\right]\delta(\tau-\tau') +
\dfrac{4}{S_\star T_\star^3}
\ddot{ t}_{\mathrm{inst}}(\tau)
\ddot{ t}_{\mathrm{inst}}(\tau')\,,
\end{equation}
and the integral kernel of the free fluctuation operator as
\begin{equation}
    M_0(\tau,\tau') = - \dfrac{1}{T_\star^2}
    \dfrac{d^2}{d\tau^2}\delta(\tau-\tau')\,.
\end{equation}
In this appendix, we present a comprehensive analysis of the fluctuations operators for the reversed $\phi^4$ model. In order to do that, we rewrite
\begin{equation}
    \dfrac{\det'M_0}{\det'M}
    = \dfrac{\det'M_0/\det'M_{\mathrm{loc}}}{\det'M/\det'M_{\mathrm{loc}}}\,.
\end{equation}

\subsection{Local contribution}

Let us start computing explicitly the local contribution $M_{\mathrm{loc}}$ of the fluctuation operator $M$ in our example. As shown in \eqref{eq:Omega_phi4}, the effective frequency $\Omega^2(\tau)$ along the instanton
trajectory is given by 
\begin{equation}
    \Omega^2(\tau) =  \left. \dfrac{1}{2}\dfrac{d^2m_{\mathrm{eff}}}{dt^2} \right|_{t_{\mathrm{inst}}(\tau)} = 3\lambda A^2\omega^2 \cosh(2\omega x_4(\tau)) = 3\lambda A^2\omega^2 \dfrac{1+k\operatorname{sn}^2\left(u\mid k\right)}{1-k\operatorname{sn}^2\left(u\mid k\right)}\,,
\end{equation}
where, for brevity, we define $k = 1 - \dfrac{3\lambda A^2}{p^2 + m^2}$ and $u = K(k)(1-4\tau)$. Applying the chain rule, we obtain
\begin{equation}
    \dfrac{d^2}{d\tau^2} = 16K^2(k)\dfrac{d^2}{du^2}\,.
\end{equation}
As a result, the local contribution of the fluctuation operator can be written in the new variable as
\begin{equation}
    M_{\mathrm{loc}} = \omega^2(p^2 + m^2)
    \left[- \dfrac{d^2}{du^2} - (1-k) \dfrac{ 1+k\operatorname{sn}^2(u\mid k)}{1 - k\operatorname{sn}^2(u\mid k)}
    \right]\,,
\end{equation}
where we have applied the definition of $T_{\star}$, given by \eqref{eq:T_star}. If we now define $v = u + K(k)$, the operator can be simplified to  
\begin{equation}
    M_{\mathrm{loc}} = \omega^2(p^2 + m^2)\left[-\dfrac{d^2}{dv^2} +2k\operatorname{sn}^2(v\mid k) -(1+k)\right]\,.
\end{equation}
Remarkably, the local component can be written in a more compact form as follows
\begin{equation}
    M_{\mathrm{loc}} = \omega^2(p^2 + m^2) \left[\mathcal{L}_k -(1+k)\right]\,,
\end{equation}
where
\begin{equation}\label{eq:Lame_operator}
    \mathcal{L}_k = -\dfrac{d^2}{dv^2} +2k\operatorname{sn}^2(v\mid k)\,,
\end{equation}
is the Lamé operator of order one. Thus, the spectral equation $M_{\mathrm{loc}}y(v) = \Lambda y(v)$ can be recast as the following Lamé equation
\begin{equation}\label{eq:Lame_equation}
    y''(v) + \left[h-2k\operatorname{sn}^2(v\mid k)\right]y(v)=0\,,
\end{equation}
with $h = 1 + k + \dfrac{\Lambda}{\omega^2(p^2 + m^2)}$. As shown in \cite{Beccaria2010}, for a Lamé operator of the form \eqref{eq:Lame_operator}, one can verify that, on an interval of length $4K(k)$ with periodic boundary conditions, the characteristic determinant is given by
\begin{equation}\label{eq:Lk_characteristic}
    \det\left[\mathcal{L}_k-h\right]
    \propto
    4\sinh^2\left[2K(k)Z(\alpha\mid k)\right]\,,
\end{equation}
where the parameter $\alpha$ is related to the spectral parameter through \cite{Beccaria2010}
\begin{equation}\label{eq:Sn_Lambda}
    \operatorname{sn}^2(\alpha\mid k)
    = \dfrac{1+k-h}{k} =-\frac{\Lambda}{k\omega^2(p^2+m^2)}\,.
\end{equation}
Here, $Z(\alpha\mid k)$ is the Jacobi zeta function. The strategy to determine the primed determinant consists in expanding the characteristic determinant \eqref{eq:Lk_characteristic} around the value of $\alpha$ associated with the zero mode. For the Lamé operator \eqref{eq:Lame_operator}, the zero mode corresponds to $h=1+k$, or equivalently, $\alpha=0$, and is proportional to
\begin{equation}\label{eq:zero_mode}
    y_0(v)=\operatorname{sn}(v\mid k).
\end{equation}
Since the zero mode \eqref{eq:zero_mode} is the only vanishing eigenvalue of the Lamé operator \eqref{eq:Lame_operator}, the primed determinant can be extracted from the coefficient of the linear term in the expansion of the characteristic determinant around $\Lambda=0$. More precisely, we have
\begin{equation}
    \det(M_{\mathrm{loc}}-\Lambda)
    =
    -\Lambda\det{}'M_{\mathrm{loc}}+O(\Lambda^2).
\end{equation}
To perform this expansion, we use
\begin{eqnarray}
    Z(\alpha\mid k)
    &=&\alpha\left(1-\frac{E(k)}{K(k)}\right)
    +O(\alpha^3)\,,\\
    \sinh x
    &=&x+O(x^3)\,.
\end{eqnarray}
Substituting these expressions into \eqref{eq:Lk_characteristic}, we obtain
\begin{equation}
    \det\left[\mathcal{L}_k-h\right]
    \propto
    16[K(k)-E(k)]^2\alpha^2
    +O(\alpha^4)\,.
\end{equation}
Furthermore, from \eqref{eq:Sn_Lambda}, and using
\begin{equation}
    \operatorname{sn}(\alpha\mid k)
    =\alpha+O(\alpha^3)\,,
\end{equation}
we find
\begin{equation}
    \alpha^2
    =
    -\frac{\Lambda}{k\omega^2(p^2+m^2)}
    +O(\Lambda^2)\,.
\end{equation}
Therefore,
\begin{equation}
    \det\left[\mathcal{L}_k-h\right]
    \propto
    -\frac{16[K(k)-E(k)]^2}
    {k\omega^2(p^2+m^2)}\,\Lambda
    +O(\Lambda^2)\,.
\end{equation}
Consequently, the primed determinant of the local contribution is proportional to
\begin{equation}
    \det{}' M_{\mathrm{loc}}
    \propto
    -\frac{16[K(k)-E(k)]^2}
    {k\omega^2(p^2+m^2)}\,.
\end{equation}
For the free operator $M_0$, we can follow a similar procedure. In terms of the variable $v$, it reads
\begin{equation}
    M_0=-\omega^2(p^2+m^2)\frac{d^2}{dv^2}\,.
\end{equation}
Introducing $q^2=\Lambda/[\omega^2(p^2+m^2)]$, the characteristic determinant with periodic boundary conditions over an interval of length $4K(k)$ is proportional to
\begin{equation}
    \det(M_0-\Lambda)
    \propto
    2-2\cos(4K(k)q)\,.
\end{equation}
Expanding around $q=0$, we obtain
\begin{equation}
    \det(M_0-\Lambda)
    \propto
    \frac{16K^2(k)}{\omega^2(p^2+m^2)}\Lambda
    +O(\Lambda^2)\,.
\end{equation}
Thus, the primed determinant is proportional to
\begin{equation}
    \det{}' M_0
    \propto
    -\frac{16K^2(k)}
    {\omega^2(p^2+m^2)}\,.
\end{equation}
Since $M_{\mathrm{loc}}$ and $M_0$ have the same leading differential term and are defined on the same interval with identical periodic boundary conditions, the common normalization factor cancels in their ratio. We thus arrive at
\begin{equation}
    \frac{\det{}' M_0}{\det{}' M_{\mathrm{loc}}}
    =
    \frac{kK^2(k)}{[K(k)-E(k)]^2}\,.
\end{equation}

\subsection{Nonlocal contribution}

We now have to take into account the nonlocal correction to the fluctuation operator. The full fluctuation operator \eqref{eq:Operator_M} can be written as
\begin{equation}
    M=M_{\mathrm{loc}} - \frac{4}{S_\star T_\star^3}|\ddot{\bar g}\rangle\langle \ddot{\bar g}|\,,
\end{equation}
where $\langle\tau|\ddot{\bar g}\rangle = -i\ddot{ t}_{\mathrm{inst}}(\tau)$ and $\langle \ddot{\bar g}|\tau'\rangle = - i \ddot{ t}_{\mathrm{inst}}(\tau')$. The instanton trajectory between a complex-conjugate pair for the reversed $\phi^4$ model is given by
\begin{equation}
    t_{\mathrm{inst}}(\tau) = j\dfrac{\pi}{\omega} + i  \frac{1}{\omega}
\operatorname{artanh}
\left[
\sqrt{k}\,
\operatorname{sn}
\left(u \mid k\right)
\right]\,.
\end{equation}
Here we have used that the imaginary component of the instanton trajectory is given by \eqref{eq:x4}. The first derivative of the instaton trajectory with respect to $\tau$ is then
\begin{equation}\label{eq:T_inst_dot}
    \dot{t}_\mathrm{inst} = - \dfrac{4iK\sqrt{k}}{\omega} \operatorname{sn}(v \mid k)\,.
\end{equation}
Note that it is proportional to the zero mode $y_0(v)$ of the local component $M_{\mathrm{loc}}$. As a result, $\ddot{\bar t}$ and $\dot{\bar t}$ are orthogonal, and $y_0(v)$ is also a zero mode of the full fluctuation operator $M$. Hence, let us restrict the fluctuation operator to the subspace orthogonal to this zero mode. Making use of the Fredholm determinant identity for rank-one operators, we obtain \cite{Poppe:1987}
\begin{equation}\label{eq:Matrix_Lema}
    \dfrac{\det{}' M}{\det{}' M_{\mathrm{loc}}} = 
    1 - \frac{4}{S_\star T_\star^3}\langle \ddot{\bar g}|M_{\mathrm{loc},\perp}^{-1}|\ddot{\bar g}\rangle\,,
\end{equation}
where $M_{\mathrm{loc},\perp}^{-1}$ denotes the inverse of the local fluctuation operator restricted to the subspace orthogonal to the translational zero mode. Differentiating \eqref{eq:T_inst_dot} with respect to $\tau$, we determine
\begin{eqnarray}
   \ddot{\bar t}_{\mathrm{inst}}(\tau) =  i \dfrac{16\sqrt{k}\,K^2(k)}{\omega}
\operatorname{cn}(v \mid k)\operatorname{dn}(v\mid k)\,,
\end{eqnarray}
where $\operatorname{cn}(v \mid k)$ and $\operatorname{dn}(v\mid k)$ are the elliptic cosine and delta amplitude functions, respectively. In order to determine $|z\rangle = M_{\mathrm{loc},\perp}^{-1}|\ddot{\bar g}\rangle$, we can solve the following differential equation
\begin{equation}\label{eq:Inhomogeneous}
    \omega^2(p^2 + m^2)
    \left[\mathcal L_k-(1+k)\right]z(v) = -i \ddot{\bar t}_{\mathrm{inst}}(v)\,,
\end{equation}
with periodic boundary conditions in the range $v \in [0,4K(k)]$. This inhomogeneous differential equation can be rewritten as
\begin{equation}
    \left[\mathcal L_k-(1+k)\right]Z(v) = \dot{y}_0(v)\,,
\end{equation}
by introducing the following definition $z(v) = \dfrac{16\sqrt{k}\,K^2(k)}{\omega^3(p^2 + m^2)}Z(v)$. 

A solution of the associated homogeneous equation is
\begin{equation}
    y_h^{(1)}(v) = y_0(v) = \operatorname{sn}(v\mid k)\,.
\end{equation}
Let us consider now a second homogeneous solution $y_h^{(2)}$ that is normalized in such a way that the Wronskian is $W(y_h^{(1)},y_h^{(2)}) = 1$. Since $y_h^{(2)}(v + 4K(k))$ is also a solution of the $4K(v)$-periodic homogeneous differential equation, it must fulfill
\begin{equation}\label{eq:B_unknown}
    y_h^{(2)}(v + 4K(k)) =a y_h^{(2)}(v) + b y_h^{(1)}\,. 
\end{equation}
Due to the normalization through the Wronskian, it is straightforward to verify that $a = 1$. On the other hand, when dividing the Wronskian $W(y_h^{(1)},y_h^{(2)}) = 1$ with respect to $y_h^{(1)}$, we obtain, wherever $y_h^{(1)} \neq 0$,
\begin{equation}
    y_h^{(2)}(v) = y_h^{(1)}(v)\int^v \dfrac{ds}{(y_h^{(1)}(s))^2}\,. 
\end{equation}
This expression can be recast as 
\begin{equation}
    y_h^{(2)}(v)
    =
    -\operatorname{cn}(v,k)\operatorname{dn}(v,k)
    +k\operatorname{sn}(v,k)
    \int^v \operatorname{sn}^2(s,k)\,ds\,.
\end{equation}
Therefore,
\begin{equation}
    y_h^{(2)}(v+4K) =
    y_h^{(2)}(v)
    +
    k\, y_h^{(1)}(v) \int_v^{v+4K} \operatorname{sn}^2(s,k)\, ds\,.
\end{equation}
Comparing this expression with \eqref{eq:B_unknown}, we identify
\begin{equation}
    b = k \int_v^{v+4K}ds\, \operatorname{sn}^2(s,k) = 4\left(K(k) - E(k)\right)\,,
\end{equation}
and we finally deduce that
\begin{equation}
    y_h^{(2)}(v + 4K(k)) = y_h^{(2)}(v) + 4\left(K(k) - E(k)\right) y_h^{(1)}\,.
\end{equation}
Let us now solve the complete inhomogeneous equation \eqref{eq:Inhomogeneous}. A particular solution is given by
\begin{equation}
    y_p(v) = -\dfrac{v}{2}y_h^{(1)}(v) \,.
\end{equation}
Then, the general solution of the inhomogeneous problem is
\begin{equation}
    Z(v) = y_p(v) + c y_h^{(1)}(v) + dy_h^{(2)}(v)\,.
\end{equation}
However, the particular solution $y_p(v)$ and the second inhomogeneous solution $y_h^{(2)}(v)$ are not $4K(k)$-periodic, in contrast to $y_h^{(1)}(v)$. As a consequence, we must find the the value of $d$ that ensures the periodicity of $Z(v)$. It can be verified that periodicity requires 
\begin{equation}
    d = \dfrac{K(k)}{2\left(K(k) - E(k)\right)}\,.
\end{equation}
On the other hand, the value of $c$ is fixed by imposing by imposing the orthogonality of $Z(v)$ to the zero mode, which coincides with $y_h^{(1)}(v)$. This condition yields $c = 0$. Therefore, we finally obtain the following expression for the general solution of the inhomogeneous differential equation
\begin{equation}
    Z(v) = y_p(v) + \dfrac{K(k)}{2\left(K(k) - E(k)\right)} y_h^{(2)}(v)\,.
\end{equation}
Now, we are in a position to compute the matrix element in \eqref{eq:Matrix_Lema}, which can be written in integral form as
\begin{equation}    
    \langle \ddot{\bar g}|M_{\mathrm{loc},\perp}^{-1}|\ddot{\bar g}\rangle
    = - \int_0^1d\tau
    \int_0^1d\tau'\,
    \ddot{\bar t}(\tau)G_\perp(\tau,\tau')\ddot{\bar t}(\tau')\,,
\end{equation}
where $G_\perp(\tau,\tau')$ is the Green function or, in terms of $v$, as 
\begin{equation}    
    \langle \ddot{\bar g}|M_{\mathrm{loc},\perp}^{-1}|\ddot{\bar g}\rangle
    = -\dfrac{1}{\omega^24K(k)(p^2 + m^2)}\int_0^{4K(k)} d v
    \int_0^{4K(k)}d v'\,
    \ddot{\bar t}(v)G_\perp(v,v')\ddot{\bar t}(v')\,.
\end{equation}
Recall that the second derivative of the instanton trajectory is proportional to the derivative of the zero mode. Then,
\begin{equation}    
    \langle \ddot{\bar g}|M_{\mathrm{loc},\perp}^{-1}|\ddot{\bar g}\rangle
    = \dfrac{64k K^3(k)}{\omega^4(p^2 + m^2)}\int_0^{4K(k)} d v
    \int_0^{4K(k)}d v'\,
    \dot{y}_0(v)G_\perp(v,v')\dot{y}_0(v')\,.
\end{equation}
Using the defining relation between the Green function and the inverse operator, we can express the matrix element as
\begin{equation}\label{eq:Green}    
    \langle \ddot{\bar g}|M_{\mathrm{loc},\perp}^{-1}|\ddot{\bar g}\rangle
    = \dfrac{64k K^3(k)}{\omega^4(p^2 + m^2)}\int_0^{4K(k)} dv\,
    \dot{y}_0(v)Z(v)\,.
\end{equation}
By means of the normalization through the Wronskian, the last integral can be computed analytically
\begin{equation}\label{eq:Integral}
    \int_0^{4K(k)} dv\,
    \dot{y}_0(v)Z(v) = \dfrac{K(k) - E(k)}{k} -\dfrac{K^2(k)}{\left(K(k) - E(k)\right)}\,.
\end{equation}
Therefore,
\begin{equation}\label{eq:Matrix_Element}    
    \langle \ddot{\bar g}|M_{\mathrm{loc},\perp}^{-1}|\ddot{\bar g}\rangle
    = \dfrac{64k K^3(k)}{\omega^4(p^2 + m^2)}\left[\dfrac{K(k) - E(k)}{k} -\dfrac{K^2(k)}{K(k) - E(k)} \right]\,.
\end{equation}
Substituting the definitions of $S_{\star}$ and $T_\star$, given by \eqref{eq:inst_action_phi4} and \eqref{eq:T_star}, respectively, we finally find that
\begin{equation}
     \dfrac{\det{}' M}{\det{}' M_{\mathrm{loc}}} = \frac{kK(k)^2}{[K(k)-E(k)]^2}\,,
\end{equation}
from the Fredholm determinant identity \eqref{eq:Matrix_Lema}. As a result,
\begin{equation}
    \dfrac{\det'M_0}{\det'M}
    = \dfrac{\det'M_0/\det'M_{\mathrm{loc}}}{\det'M/\det'M_{\mathrm{loc}}} = 1\,.
\end{equation}
These results can be generalized to $n$-instanton processes, recalling that $S^n_{\mathrm{inst}} = n S_{\mathrm{inst}}$ and $T^n_{\star} = n T_{\star}$, as explained in \cite{Alexeev:2025}. Now, the interval is instead $v \in [0,4nK(k)]$. Following the same procedure as above, it can be verified that
\begin{equation}
    \dfrac{\det'M_0^{(n)}}{\det'M^{(n)}}
    = 1\,.
\end{equation}

\subsection{Phase of the Gaussian integral}

Finally, we are left with the computation of the phase arising from the Gaussian functional integral in \eqref{eq:iW_appendix}. To this end, we first determine the number of negative eigenvalues of the local fluctuation operator $M_{\mathrm{loc}}$. Note that the spectrum of $\mathcal{L}_k$ is given by the following allowed bands \cite{Beccaria2010}
\begin{equation}\label{eq:Spectral_Band}
    \sigma(\mathcal{L}_k) = [k,1]\cup[1+k,\infty]\,.
\end{equation}
Then, for all modes where $k \leq h \leq 1$, the eigenvalues $\Lambda$ of $M_{\mathrm{loc}}$ are negative. Since the potential in \eqref{eq:Lame_equation} has fundamental period $2K(k)$, its Bloch solutions satisfy
\begin{equation}\label{eq:Condition_2K}
    y(v + 2K(k)) = e^{2iK(k)\mu}y(v)\,,
\end{equation}
where $\mu$ is the Floquet exponent. However, our range domain extends over $v \in [0,4nK]$. Then, imposing $4nK(k)$-periodic boundary conditions, we obtain
\begin{equation}
    y(v + 4nK(k)) = e^{4inK(k)\mu}y(v)\,,
\end{equation}
and we deduce that the allowed values for the Floquet exponent $\mu$ are
\begin{equation}\label{eq:Allowed_l}
    \mu_l = \dfrac{\pi l}{2nK(k)}\,, \quad l  = 0, \ldots, 2n-1\,.
\end{equation}
The Floquet discriminant $D(h)$ is defined as the trace of the monodromy matrix over one fundamental period $2K(k)$ of the potential. Since the determinant of the monodromy matrix is unity in our case, its two eigenvalues are $e^{\pm 2iK(k)\mu}$, and the discriminant reads
\begin{equation}
    D(h)=2\cos\left(2K(k)\mu\right)\,.
\end{equation}
Substituting the allowed values of the Floquet exponent \eqref{eq:Allowed_l}, we obtain the spectral condition
\begin{equation}\label{eq:Discriminant}
    D(h_l)=2\cos\left(\frac{\pi l}{n}\right)\,, \qquad l=0,\ldots,2n-1\,.
\end{equation}
Moreover, since $\cos\left(\frac{\pi l}{n}\right) = \cos\left(\frac{\pi(2n-l)}{n}\right)$, the spectral values associated with $l$ and $2n-l$ coincide. Thus, the eigenvalues in the interior of the first band are doubly degenerate, whereas those at the band edges are non-degenerate. Therefore, the first allowed band contains two non-degenerate edge states and $n-1$ doubly degenerate eigenvalues. Consequently, it contains a total of $2n$ eigenstates, all of which correspond to negative eigenvalues of the local fluctuation operator. 

Remarkably, the nonlocal contribution does not change the number of negative modes of the fluctuation operator. This can be understood by continuously interpolating between the local and full operators. Since the matrix element in \eqref{eq:Matrix_Element} is negative, the corresponding rank-one perturbation cannot introduce a new zero eigenvalue to $M$ along this interpolation, because $\det{}' M/\det{}' M_{\mathrm{loc}} > 0$. Consequently, the number of negative modes remains unchanged. Finally, since each negative mode of the total fluctuation operator $M$ contributes with the imaginary unit to the phase of the Gaussian integral as shown in \cite{Alexeev:2025}, we obtain
\begin{equation}
    \xi_{\mathrm{Gauss}} = (-i)^{2n} = (-1)^n\,.
\end{equation}
As a result, the expression \eqref{eq:iW_appendix} is finally written as
\begin{equation}
    iW =
    \dfrac{V}{4}
    \int \dfrac{d^Dp}{(2\pi)^D}
    \sum_{\text{saddles}}
    \dfrac{(-1)^n}{n}
    e^{-S_\star[t_{\mathrm{inst}}]}
    \,.
\end{equation}
where $S_{inst,j}$ is the instanton action for the $j$-th particle-production event. 

\subsection*{Acknowledgments}
We thank Jarah Evslin, Eliezer Rabinovici and Manuel Gadella for useful discussions.
The work of S.B. is supported by the INFN special research project grant ``GAST'' (Gauge and String Theories). S.N.O. has been supported by the grant PID2023-148409NB-I00 MTM. S.N.O. also acknowledges financial support from the European Social Fund, the Operational Programme of the Junta de Castilla y Le\'on, and the Regional Ministry of Education. Financial support from the Department of Education of the Junta de Castilla y León and FEDER Funds is also gratefully acknowledged through the grant CLU-2023-1-05.
		
\printbibliography[heading=bibintoc, title={References}]

\end{document}